%% file: main_v1.1.tex
\documentclass[12pt]{article}
\usepackage[T1]{fontenc}
\usepackage[utf8]{inputenc}
\usepackage{lmodern}
\usepackage[margin=1in]{geometry}
\usepackage{amsmath,amssymb,amsthm,bm}
\usepackage{booktabs}
\usepackage{graphicx}
\usepackage[round]{natbib}
\usepackage{setspace}
\usepackage[nolists,heads]{endfloat}
\usepackage[hidelinks]{hyperref}
\usepackage{xcolor}
\newif\ifrevmarks \revmarksfalse
\newcommand{\rev}[1]{\ifrevmarks{\color{red}#1}\else#1\fi}
\newenvironment{revblock}{\ifrevmarks\color{red}\fi}{}
\graphicspath{{figures/}}
\input{results-macros}
\newtheorem{proposition}{Proposition}
\newtheorem{theorem}{Theorem}
\newtheorem{corollary}{Corollary}
\newtheorem{lemma}{Lemma}
\theoremstyle{definition}
\newtheorem{definition}{Definition}
\theoremstyle{remark}

\newcommand{\Eover}{E_{\mathrm{over}}}
\newcommand{\Eunder}{E_{\mathrm{under}}}
\newcommand{\Splus}{S_{+}}
\newcommand{\Sminus}{S_{-}}
\newcommand{\Prob}{\mathrm{P}}
\newcommand{\Lab}{L}

\begin{document}

\begin{titlepage}
\begin{center}
{\large\bfseries Controlling population-misattribution errors in biomarker-stratified confirmatory trials}\\[2ex]
Kentaro Takeda$^{1,\ast}$ and Masahiro Kojima$^{2}$\\[1ex]
{\small $^{1}$Quantitative Sciences and Evidence Generation, Astellas Pharma Global Development
Inc., Northbrook, IL, USA\\
$^{2}$Department of Data Science for Business Innovation, Chuo University, Bunkyo-ku, Tokyo, Japan\\
$^{\ast}$\emph{email:} kentaro.takeda@astellas.com}
\end{center}
\vspace{2ex}
\noindent\textbf{Running head:} Population misattribution in enrichment trials
\end{titlepage}

\thispagestyle{empty}   
\noindent\textbf{Abstract.}
\begin{revblock}
A confirmatory trial that tests a targeted therapy in the full population and in a
biomarker-positive subgroup ends with two decisions: whether the treatment works, settled by the
hypothesis tests, and in whom it is labeled. Control of the family-wise error rate concerns the
first decision only. We treat the second as a decision in its own right, with two errors:
over-labeling, a full-population label when marker-negative patients do not benefit, and
under-labeling, a label restricted to the subgroup when they do benefit. Neither is
controlled by the usual closed testing procedures; as the subgroup effect grows, the over-labeling
probability approaches one. Consistency criteria that gate the full-population
label on the marker-negative test statistic fix the worst-case over-labeling rate; we show what
they imply for under-labeling, with both rates characterized over the subgroup effect, a nuisance parameter
for the labeling decision. The two rates determine the information the marker-negative stratum
must carry, through a bound for every rule that issues a label with probability tending to one as
the subgroup effect grows, attained by the gated closed test under a simple condition; the number of marker-negative events required can far exceed
the number needed for power. The gate leaves the hypothesis tests unchanged. We give inference
for the marker-negative effect conditional on the labeling decision, exact in the normal model,
and illustrate design and reporting with an olaparib trial whose indication was restricted to a
subgroup.
\end{revblock}

\vspace{2ex}
\clearpage
\setcounter{page}{1}   

\section{Introduction}\label{sec:intro}

Confirmatory trials of targeted therapies commonly test the treatment effect in the full
population $F$ and in a prespecified biomarker-positive subgroup $\Splus$, with the
family-wise error rate (FWER) controlled by a closed testing procedure
\citep{SongChi2007,AloshHuque2009,SpiessensDebois2010}.
\rev{The trial, however, ends with two decisions rather than one. The hypothesis tests decide
whether the treatment works; the regulatory decision that follows is \emph{in whom} it is
labeled, $F$ or $\Splus$. The second decision has its own two errors, and FWER control alone does
not control them.} When the benefit is confined to $\Splus$ but the overall test is
significant, the full-population claim is not a type~I error, because the full-population
null hypothesis is false; yet patients in the complement $\Sminus$ are labeled for a
treatment that does not help them. Conversely, a trial can end with an $\Splus$-only claim
when $\Sminus$ patients also benefit. \rev{We call the first error over-labeling and the
second under-labeling. Both are properties of the labeling rule, not of the tests: under the
standard closed testing procedures considered here, without a requirement on the marker-negative
stratum, the probability of over-labeling approaches one as the subgroup effect grows, at any
level $\alpha$.}

Regulatory guidance stresses that the evidence of benefit in the marker-negative population
determines the breadth of the indication \citep{FDA2019Enrichment,EMA2019Subgroups}, and advisory
committees have discussed restricting indications despite a significant overall result
\citep{ODAC2023PROpel}. The statistical literature has addressed the question through consistency
requirements \citep{Millen2012,Millen2014,Rothmann2012,AloshHuque2013} and through the
complementary-subgroup error rate of \citet{AloshHuqueKoch2015}, the probability of a
full-population claim when the complement does not benefit \citep[for a review,
see][]{Ondra2016}; utility-based approaches instead choose the label population by penalizing
wrong populations \citep{GrafPoschKoenig2015}. \citet{AloshHuqueKoch2015} evaluated this rate at
the design alternative for an interaction-test criterion, a supportive criterion
\citep{KochSchwartz2014} and a consistency criterion that requires the marker-negative test
statistic to exceed a prespecified critical value, and noted that its level may be chosen on
clinical grounds such as the toxicity of the treatment. We call a rule of this kind, which
allows the full-population claim only when the marker-negative data meet a prespecified criterion,
a \emph{consistency gate}; the consistency criterion is the gate studied here. \rev{These
evaluations are at a design alternative. Building on the decision frameworks of
\citet{Millen2012} and \citet{GrafPoschKoenig2015}, we formulate joint worst-case constraints on
over- and under-labeling over the whole range of the subgroup effect, derive the marker-negative
information required to meet them, and identify when the gated closed test attains this
requirement.}

\rev{This paper treats the label population as a decision with its own error rates and states
what a design needs to control them.} (i) We define over-labeling together with its dual,
under-labeling, and characterize the worst cases of both over the effect in the
marker-positive subgroup, a nuisance parameter for the labeling question. (ii) We derive a
lower bound on the information, equivalently the number of events, that the marker-negative stratum
needs for both rates to be small under any rule that labels some population when the subgroup
effect is large, and give a condition under which the gated closed test attains it, so that the
bound becomes a sample-size requirement. (iii) We place the consistency requirements that
threshold the marker-negative statistic or its estimate in one family of gates and show that
thresholds on the effect scale correspond to clinical criteria other than the absence of benefit.
(iv) We give inference for the marker-negative effect conditional on the labeling decision
\citep{Lee2016,FithianSunTaylor2014}, in the spirit of conditional estimation after subpopulation
selection \citep{KimaniToddStallard2015,StallardKimani2018}. The gate does not change the
rejections of the closed test, so its FWER is unchanged. \rev{The bound in (ii)
rests on the Neyman--Pearson lemma and the inference in (iv) on truncated normal distributions;
what is added is the formulation of the two labeling errors, the reduction under which the
Neyman--Pearson bound applies to rules that may use the subgroup data in any way, and the
design consequences.} We illustrate design and reporting with
the published summary statistics of a trial whose indication was restricted to a
biomarker-defined subgroup.

\section{Setting and the two misattribution error families}\label{sec:setting}

This section sets out the statistical model and the closed test
(Section~\ref{sec:model}), the rule that turns the rejected hypotheses into a label population
(Section~\ref{sec:label}), and the two error rates studied in the rest of the paper
(Section~\ref{sec:errors}).

\subsection{Normal model, hypotheses and closed testing}\label{sec:model}
Consider a two-arm randomized trial with 1:1 allocation and a binary biomarker with prevalence
$\pi$ of $\Splus$. The theory of Sections~\ref{sec:bounds} and~\ref{sec:inference} is developed in
the normal model with fixed information: stratum statistics
\begin{equation}\label{eq:model}
Z_{+} \sim N(\theta_{+}\sqrt{I_{+}},1),\qquad Z_{-} \sim N(\theta_{-}\sqrt{I_{-}},1),
\qquad Z_{+}\perp Z_{-},
\end{equation}
with effects $\theta_{\pm}$ (positive values favor treatment) and known information
$I_{\pm}$ (about a quarter of the number of events $d_{\pm}$ for a log-rank statistic under
1:1 allocation), and the combined statistic
$Z_F = \rho Z_{+} + \sqrt{1-\rho^2}\,Z_{-}$ with $\rho = \{I_{+}/(I_{+}+I_{-})\}^{1/2}$, whose mean
is $\theta_F(I_{+}+I_{-})^{1/2}$ with $\theta_F = \rho^2\theta_{+} + (1-\rho^2)\theta_{-}$. When
the event rates are similar in the two strata, $\rho^2$ is close to the prevalence $\pi$, and at the
design stage we take $\rho^2=\pi$. Write $\mu_{\pm} = \theta_{\pm}\sqrt{I_{\pm}}$. The theoretical
results below hold exactly under model~\eqref{eq:model}.

\paragraph{Time-to-event endpoints.} For time-to-event endpoints the normal model
provides a working approximation to the stratum log-rank statistics. The negative log hazard
ratios $\beta_j=-\log\mathrm{HR}_j$ index the survival-data scenarios; their connection with the
effects $\theta_j$ of the normal model, the design calculations and the use of the observed
information are described in Section~\ref{sec:tte}. The same structure holds for continuous and
binary endpoints with the corresponding information.

The hypotheses are $H_F:\theta_F\le 0$ and $H_{+}:\theta_{+}\le 0$. A closed test
\citep{MarcusPeritzGabriel1976} rejects the intersection $H_F\cap H_{+}$ when
$(Z_F,Z_{+})\in R_\cap$ and then rejects $H_F$ on $R_F = R_\cap\cap\{Z_F > z_{1-\alpha}\}$ and
$H_{+}$ on $R_{+} = R_\cap\cap\{Z_{+}>z_{1-\alpha}\}$, where $z_q$ is the standard normal
$q$-quantile. We consider the weighted Bonferroni, weighted Simes and weighted parametric
intersection tests \citep{Simes1986,Bretz2011}; the parametric test uses
$R_\cap = \{Z_F > z_{1-k w_F\alpha}\}\cup\{Z_{+} > z_{1-k(1-w_F)\alpha}\}$ with $k\ge 1$
chosen so that $\Prob(R_\cap)=\alpha$ under $\theta_{+}=\theta_{-}=0$, using the
correlation $\rho$ \citep{SpiessensDebois2010}.

\subsection{Label population}\label{sec:label}
As in the Introduction, a \emph{consistency gate} is a criterion on the marker-negative
data that the full-population claim must meet; formally, it is an event $G$ that depends on the
data through $Z_{-}$. The statistic gate is $G_g=\{Z_{-}>g\}$: the one-sided $p$-value for
$\theta_{-}\le 0$ in $\Sminus$ is below $1-\Phi(g)$, or equivalently the one-sided lower confidence
bound for $\theta_{-}$ with confidence level $\Phi(g)$ exceeds zero. The label population $\Lab$ is
\begin{itemize}
\item $F$ if $H_F$ is rejected and $G$ is passed;
\item $\Splus$ if $H_{+}$ is rejected and $\Lab\ne F$;
\item $\emptyset$ (no label) otherwise.
\end{itemize}
When $H_F$ is rejected but the gate fails, the label is therefore $\Splus$ if $H_{+}$ is also
rejected and empty otherwise. Every label is backed by a rejected hypothesis, and the gate never
changes which hypotheses are rejected; it changes only the label.

\subsection{Error rates}\label{sec:errors}
\begin{definition}\label{def:errors}
For $\theta=(\theta_{+},\theta_{-})$ and a minimal clinically meaningful effect
$\Delta>0$ in $\Sminus$, define the over-labeling and under-labeling rates
\begin{align*}
\Eover(\theta) &= \Prob_\theta(\Lab = F), & \theta&\in\Theta_{\mathrm{o}}=\{\theta_{-}\le 0\},\\
\Eunder(\theta) &= \Prob_\theta(\Lab = \Splus), & \theta&\in\Theta_{\mathrm{u}}(\Delta)=\{\theta_{-}\ge \Delta\},
\end{align*}
and their suprema $\bar\varepsilon_{\mathrm{o}}=\sup_{\Theta_{\mathrm{o}}}\Eover$ and
$\bar\varepsilon_{\mathrm{u}}(\Delta)=\sup_{\Theta_{\mathrm{u}}(\Delta)}\Eunder$.
\end{definition}
On $\Theta_{\mathrm{o}}\cap\{\theta_F>0\}$ the hypothesis $H_F$ is false, so a
full-population claim is not counted by the FWER. Under-labeling does not count the absence of a
label, so a rule that labels nothing more often can have a smaller $\Eunder$; we therefore report
the probability of no label alongside the error rates, and the lower bound of
Section~\ref{sec:bounds} assumes that a label is issued with probability tending to one as the
subgroup effect grows. A criterion that tolerates a small effect, $\theta_{-}\le\delta_0$ with
$0<\delta_0<\Delta$, is handled by the same results with the gate shifted to $g+\delta_0\sqrt{I_{-}}$ and
$\Delta$ replaced by $\Delta-\delta_0$ (Proposition~\ref{prop:gates} with $m=-\delta_0$).

\section{Procedures with a consistency gate and their error bounds}\label{sec:bounds}

This section answers four questions in turn. How large can over-labeling be, with and
without a gate (Proposition~\ref{prop:over})? How large is under-labeling once the gate controls
over-labeling (Proposition~\ref{prop:under} and Lemma~\ref{lem:mono})? Is there a limit that no rule can
beat (Theorem~\ref{thm:bound})? And when does the gated closed test achieve the best possible trade-off
(Theorem~\ref{thm:attain})? Corollary~\ref{cor:info} turns the answer into the number of
marker-negative events a design needs. Recall that $\bar\varepsilon_{\mathrm{o}}$ and
$\bar\varepsilon_{\mathrm{u}}(\Delta)$ are the worst-case over- and under-labeling rates of
Definition~\ref{def:errors}.
Throughout, the procedure is a closed test as in Section~\ref{sec:model} with one of the three
intersection tests, possibly combined with a gate. Proofs are in Web Appendix~A.

\begin{proposition}[Over-labeling with and without a gate]\label{prop:over}
Without a gate, the worst-case over-labeling rate is $\bar\varepsilon_{\mathrm{o}}=1$ for
every intersection test, whatever the FWER level. With the statistic gate $G_g$,
$\bar\varepsilon_{\mathrm{o}} = 1-\Phi(g)$, approached as $\theta_{+}\to\infty$ with
$\theta_{-}=0$ and not attained.
\end{proposition}

\begin{proposition}[Under-labeling under a statistic gate]\label{prop:under}
With the statistic gate $G_g$, the under-labeling rate $\Eunder(\theta)$, the probability of
an $\Splus$-only label at $\theta$, satisfies for every $\theta$
\[
\Eunder(\theta) \le \Phi(g-\theta_{-}\sqrt{I_{-}}) + \Prob_\theta\{(R_{+}\cap G_g)\setminus R_F\},
\qquad
\lim_{\theta_{+}\to\infty}\Eunder(\theta_{+},\theta_{-}) = \Phi(g-\theta_{-}\sqrt{I_{-}}).
\]
Hence, with $\delta=\Delta\sqrt{I_{-}}$, the worst-case under-labeling rate satisfies
$\Phi(g-\delta)\le\bar\varepsilon_{\mathrm{u}}(\Delta)\le\Phi(g-\delta)+\sup_{\Theta_{\mathrm{u}}(\Delta)}\Prob_\theta\{(R_{+}\cap G_g)\setminus R_F\}$.
\end{proposition}

The second term is the probability that the gate is passed and $H_{+}$, but not $H_F$, is
rejected; it vanishes as $\theta_{+}\to\infty$. The supremum over $\Theta_{\mathrm{u}}(\Delta)$ is
taken at $\theta_{-}=\Delta$:

\begin{lemma}[Reduction to $\theta_{-}=\Delta$]\label{lem:mono}
Assume $0<\rho<1$. Consider a closed test whose intersection rejection region is increasing in
$(Z_F,Z_{+})$ (closed under increasing either coordinate; the three tests above), with a gate of the form $\{Z_{-}>c\}$ for a constant $c$. Then
$\sup_{\theta_{+}}\Eunder(\theta_{+},\theta_{-})$ is non-increasing in $\theta_{-}$, so that
$\bar\varepsilon_{\mathrm{u}}(\Delta)=\sup_{\theta_{+}}\Eunder(\theta_{+},\Delta)$.
\end{lemma}

The proof couples $(Z_{+},Z_{-})$ with $(Z_{+}+\sqrt{1-\rho^2}\,h/\rho,\ Z_{-}-h)$, $h>0$, which
leaves $Z_F$ unchanged and keeps every $\Splus$ label (Web Appendix~A). The next result gives a
lower bound for all rules that satisfy a label-issuing condition; Theorem~\ref{thm:attain} then
identifies when the gated closed test attains it.

\begin{theorem}[Lower bound for any labeling rule]\label{thm:bound}
Let $\Lab$ be produced by any rule, possibly randomized, that is a function of
$(Z_{+},Z_{-})$ and satisfies $\Prob_\theta(\Lab\neq\emptyset)\to 1$ as $\theta_{+}\to\infty$
at $\theta_{-}=\Delta$. If $\bar\varepsilon_{\mathrm{o}}\le\varepsilon$, then
$\bar\varepsilon_{\mathrm{u}}(\Delta)\ge\Phi(z_{1-\varepsilon}-\Delta\sqrt{I_{-}})$.
\end{theorem}

The idea of the proof is that $Z_{+}$ carries no information on $\theta_{-}$: for fixed
$\theta_{+}$, the conditional probability of $\Lab=F$ given $Z_{-}$ is a test of $\theta_{-}=0$
against $\theta_{-}=\Delta$ with size at most $\varepsilon$ (the assumption
$\bar\varepsilon_{\mathrm{o}}\le\varepsilon$ is used at $\theta_{-}=0$ only), and the Neyman--Pearson
lemma bounds its power. The bound is the type~II error of the one-sided $z$-test of
$\theta_{-}\le 0$ in $\Sminus$ alone at level $\varepsilon$: whatever is observed in $\Splus$, the
label can be no more accurate than a test of the marker-negative stratum on its own. The bound is approached as $\theta_{+}\to\infty$; Web Table~6 reports the
suprema at $\theta_{-}=\Delta$ over $\mathrm{HR}_{+}\ge\res{HRcap}$.

\rev{For each fixed $\theta_{+}$, integrating over the independent $Z_{+}$ and any external
randomization turns the labeling rule into a test of $\theta_{-}$; the Neyman--Pearson lemma
bounds its power, and the label-issuing condition, which excludes the rule that never labels and
so has both error rates equal to zero, converts this bound as $\theta_{+}\to\infty$ into the
worst-case under-labeling bound. The bound does not depend on the closed test, so no choice of
intersection test or weights improves it, and the information requirement it implies is
determined by the marker-negative stratum alone.}

\begin{theorem}[Attainment by the gated closed test]\label{thm:attain}
Consider a closed test whose elementary tests reject $H_F$ when $Z_F>z_{1-\alpha}$ and $H_{+}$
when $Z_{+}>z_{1-\alpha}$ (the Bonferroni, Simes and parametric closed tests), combined with the
statistic gate $G_g$, and let $g_{\min}(\rho)=z_{1-\alpha}(1-\rho)/\sqrt{1-\rho^2}
=z_{1-\alpha}\{(1-\rho)/(1+\rho)\}^{1/2}$.
\begin{enumerate}
\item[(i)] If $g\ge g_{\min}(\rho)$, then $\{\Lab=\Splus\}=R_{+}\cap\{Z_{-}\le g\}$ and
$\bar\varepsilon_{\mathrm{u}}(\Delta)=\Phi(g-\Delta\sqrt{I_{-}})$; in particular, if
$z_{1-\varepsilon}\ge g_{\min}(\rho)$, the gate $g=z_{1-\varepsilon}$ gives
$\bar\varepsilon_{\mathrm{o}}=\varepsilon$ and attains the bound of Theorem~\ref{thm:bound}.
\item[(ii)] For every $g$, $(R_{+}\cap G_g)\setminus R_F\subseteq\{g<Z_{-}\le g_{\min}(\rho)\}$, so
that $\Phi(g-\Delta\sqrt{I_{-}})\le\bar\varepsilon_{\mathrm{u}}(\Delta)\le
\Phi\{\max(g,g_{\min}(\rho))-\Delta\sqrt{I_{-}}\}$.
\end{enumerate}
\end{theorem}

The condition says that the gate must not be weaker than the margin by which a significant
$Z_{+}$ alone can carry $Z_F$ over its critical value: on $R_{+}\cap G_g$,
$Z_F>\rho z_{1-\alpha}+\sqrt{1-\rho^2}\,g\ge z_{1-\alpha}$. At $\alpha=0.025$, $g_{\min}$ is
$\res{AttainThrOne}$, $\res{AttainThrThree}$ and $\res{AttainThrHalf}$ for $\rho^2=0.1$, $0.3$ and
$0.5$, so the gate $g=z_{0.80}=\res{PrimaryGate}$ satisfies it for $\pi\ge 0.5$. Outside the
condition, part~(ii) bounds the under-labeling rate without numerical maximization; raising the
gate to $g_{\min}(\rho)$ attains $\Phi(g_{\min}-\Delta\sqrt{I_{-}})$ exactly, which is the basis of
the column ``$D$ Thm.~2(ii)'' in Table~\ref{tab:djoint}.

\begin{corollary}[Information requirement for the marker-negative stratum]\label{cor:info}
Let $\varepsilon_{\mathrm{o}}+\varepsilon_{\mathrm{u}}<1$. For rules as in Theorem~\ref{thm:bound},
$\bar\varepsilon_{\mathrm{o}}\le\varepsilon_{\mathrm{o}}$ and
$\bar\varepsilon_{\mathrm{u}}(\Delta)\le\varepsilon_{\mathrm{u}}$ can hold together only if
\[
I_{-}\ \ge\ \left(\frac{z_{1-\varepsilon_{\mathrm{o}}}+z_{1-\varepsilon_{\mathrm{u}}}}{\Delta}\right)^{2},
\qquad\text{that is,}\qquad
d_{-}\ \gtrsim\ 4\left(\frac{z_{1-\varepsilon_{\mathrm{o}}}+z_{1-\varepsilon_{\mathrm{u}}}}{\Delta}\right)^{2}
\]
events in $\Sminus$ under 1:1 allocation. If $z_{1-\varepsilon_{\mathrm{o}}}\ge g_{\min}(\rho)$,
the gate $g=z_{1-\varepsilon_{\mathrm{o}}}$ meets both rates whenever the inequality holds, so the
requirement is then also sufficient; otherwise, by Theorem~\ref{thm:attain}(ii), it is sufficient
with $z_{1-\varepsilon_{\mathrm{o}}}$ replaced by $g_{\min}(\rho)$.
\end{corollary}

For example, with $\Delta=0.2$ (a hazard ratio of \res{HRDeltaMin} when $\theta$ is read as a
negative log hazard ratio), $\varepsilon_{\mathrm{o}}=\varepsilon_{\mathrm{u}}=0.20$ requires
about \res{DminusReqTwenty} events in $\Sminus$, and $0.10$ requires about \res{DminusReqTen}. At
$\pi=0.5$ this means about $\res{DjointHalfTwenty}$ events in total, whereas a probability $0.8$ of
a full-population label under a common hazard ratio of $\res{HRThetaStar}$ needs
$\res{DpowerHalfTwenty}$ (Table~\ref{tab:djoint}). The accuracy of the label population is
therefore governed by the information in the marker-negative stratum, not by the overall power.

The consistency requirements of the literature threshold either the statistic $Z_{-}$ or the
estimated effect; the next result places them in one family and shows what each controls.

\begin{proposition}[Other consistency gates as members of one family]\label{prop:gates}
Every gate of the form $\{Z_{-} > g_0 - m\sqrt{I_{-}}\}$ has
$\bar\varepsilon_{\mathrm{o}} = 1-\Phi(g_0-m\sqrt{I_{-}})$ and
$\lim_{\theta_{+}\to\infty}\Eunder(\theta_{+},\Delta)=\Phi(g_0-(m+\Delta)\sqrt{I_{-}})$.
This family contains the influence condition of \citet{Millen2012}
($\hat\theta_{-}>e$: $g_0=0$, $m=-e$), its Bayesian version under a flat prior
($\Prob(\theta_{-}>e\mid\text{data})>q$: $g_0=z_q$, $m=-e$), the supportive criterion
\citep{KochSchwartz2014} and the consistency criterion of
\citet{AloshHuqueKoch2015} ($m=0$), and the confidence-bound gate
$\hat\theta_{-}-z_{1-\gamma}I_{-}^{-1/2}>-m$ ($g_0=z_{1-\gamma}$, $m>0$). As $I_{-}\to\infty$:
(a) if $m>0$, $\bar\varepsilon_{\mathrm{o}}\to 1$; (b) if $-\Delta<m<0$, both
$\bar\varepsilon_{\mathrm{o}}$ and the limit of $\Eunder$ tend to $0$; (c) if $m<-\Delta$, the
limit of $\Eunder$ tends to $1$. The interaction-test criterion of \citet{AloshHuqueKoch2015},
which passes when $\sqrt{1-\rho^2}Z_{+}-\rho Z_{-}\le z_{1-\gamma}$, has
$\lim_{\theta_{+}\to\infty}\Eunder(\theta_{+},\theta_{-})=1$ for every $\theta_{-}$.
\end{proposition}

A confidence-bound gate with $m>0$ certifies $\theta_{-}>-m$, a tolerance for some harm, rather
than $\theta_{-}>0$; that its over-labeling rate for the criterion $\theta_{-}\le 0$ tends to one
reflects the different criterion, not a defect of the gate. When the criterion is the absence of
benefit, a fixed threshold on the effect scale gives error rates that change with the size of the
trial, whereas the statistic gate fixes $\bar\varepsilon_{\mathrm{o}}$ at the target.
Finally, the gate acts only on the label, not on the test:

\begin{proposition}[The gate leaves the FWER unchanged]\label{prop:fwer}
The gated procedure rejects exactly the hypotheses rejected by the underlying closed test,
so its strong FWER equals that of the closed test and is at most $\alpha$.
Moreover $\{\Lab=F\}\subseteq R_F$ and $\{\Lab=\Splus\}\subseteq R_{+}$, so a label for a population
whose null hypothesis holds ($\theta_F\le 0$ for $F$, $\theta_{+}\le 0$ for $\Splus$) has
probability at most $\alpha$.
\end{proposition}

\subsection{Design and computation}\label{sec:design}
A design specifies $\alpha$, $\pi$, the clinically meaningful effect $\Delta$ in $\Sminus$ and
the tolerated rates $(\varepsilon_{\mathrm{o}},\varepsilon_{\mathrm{u}})$, sets
$g=z_{1-\varepsilon_{\mathrm{o}}}$, and chooses the number of events so that the information in
$\Sminus$ satisfies Corollary~\ref{cor:info} (with $g_{\min}(\rho)$ in place of $g$ when
$g<g_{\min}(\rho)$); it takes the larger of this number and the number needed for power, chooses
the intersection weight $w_F$, and reports the probabilities of a full-population label, an
$\Splus$ label and no label under the design alternatives. In an event-driven trial the stratum
information is evaluated at the expected numbers of events under the assumed effects, not at
$D\pi/4$ and $D(1-\pi)/4$ (Web Appendices~E and~F). Under \eqref{eq:model} each decision
indicator is, for fixed $Z_{-}$, piecewise constant in $Z_{+}$, so every decision probability is a
one-dimensional integral of finite sums of normal probabilities, which we evaluate by
Gauss--Legendre quadrature (Web Appendix~B).

\section{Inference for the marker-negative effect after labeling}\label{sec:inference}

The naive estimate $\hat\theta_{-}=Z_{-}/\sqrt{I_{-}}$ and the lower confidence bound
$\hat\theta_{-}-z_{1-\gamma}I_{-}^{-1/2}$ ignore that a full-population label is issued only
when $Z_{-}$ is large. Because $Z_{+}$ is independent of $Z_{-}$ and its distribution does not
involve $\theta_{-}$, we condition on $Z_{+}$ as well as on the label. Given $Z_{+}=z_{+}$ and
$\Lab=F$, $Z_{-}$ is $N(\mu_{-},1)$ truncated to
$A(z_{+})=\{z:\ \text{the procedure returns }\Lab=F\text{ at }(Z_{+},Z_{-})=(z_{+},z)\}$, which for
the closed tests with a statistic gate $G_g$ is a half-line $(a(z_{+}),\infty)$ with $a(z_{+})\ge g$
(for the interaction criterion the set is also an interval, computed from its breakpoints).
No nuisance parameter remains, and the truncated normal family has a monotone likelihood ratio, so
the conditional median-unbiased estimator (CMUE) $\tilde\mu_{-}$ solving
$\Prob_{\tilde\mu_{-}}(Z_{-}\ge z_{\mathrm{obs}}\mid Z_{-}\in A(z_{+}))=1/2$ and the selective lower
confidence bound $\mu_{L}$ solving $\Prob_{\mu_{L}}(Z_{-}\ge z_{\mathrm{obs}}\mid Z_{-}\in
A(z_{+}))=\gamma$ are uniquely defined. Estimates are reported on the $\theta$ scale by dividing by
$\sqrt{I_{-}}$. Both quantities have the exact conditional properties one would want:

\begin{proposition}[Exact selective inference in the normal model]\label{prop:selective}
Under model~\eqref{eq:model} with fixed information, for every $\theta$, $\Prob_\theta(\theta_{-}\ge\mu_{L}/\sqrt{I_{-}}\mid\Lab=F)=1-\gamma$ and
$\Prob_\theta(\tilde\mu_{-}/\sqrt{I_{-}}\ge\theta_{-}\mid\Lab=F)=1/2$.
\end{proposition}

The statements hold conditionally on $(Z_{+},\Lab=F)$ and therefore conditionally on $\Lab=F$
(Web Appendix~D); this is conditioning on the selection event as in \citet{Lee2016}, with the
additional conditioning on $Z_{+}$, the statistic that carries the nuisance parameter $\mu_{+}$
\citep{FithianSunTaylor2014}. The plug-in alternative conditions on $\Lab=F$ only, with $\mu_{+}$ replaced by $Z_{+}$ in the
selection probability; it is approximate, and its coverage deteriorates when $\theta_{+}$ is small
(Section~\ref{sec:sim}). For values of $z_{+}$ with $A(z_{+})=(g,\infty)$, the conditional inference reduces to inference
from a normal distribution truncated below at $g$. The bound is always
finite but very low when $z_{\mathrm{obs}}$ lies just above $a(z_{+})$, where
$\mu_L\approx\log\gamma/\{z_{\mathrm{obs}}-a(z_{+})\}$ (Web Appendix~D); such a bound should be
reported as it is, as a statement that the data, once the decision is accounted for, say little
about the marker-negative effect. For the label we recommend reporting the CMUE together with the
statement that the data exclude $\theta_{-}<\mu_{L}/\sqrt{I_{-}}$. In an event-driven trial the
procedure is applied with the observed statistics and information, and the guarantees hold
approximately (Section~\ref{sec:sim}).

\section{Numerical study}\label{sec:sim}

\subsection{Design}
The one-sided FWER level is $\alpha=0.025$, the meaningful marker-negative effect is
$\Delta=0.2$, and the design alternative is $\theta_{+}=\theta_{-}=-\log 0.70$; in the
time-to-event simulation these are $\beta_{-}=0.2$ (hazard ratio $\res{HRDeltaMin}$) and a common
hazard ratio of $\res{HRThetaStar}$. The primary procedure is the closed test with the
weighted parametric intersection test ($w_F=0.5$) and the statistic gate
$g=z_{0.80}=\res{PrimaryGate}$ ($\varepsilon_{\mathrm{o}}=0.20$). Comparators are the
ungated Bonferroni, Simes and parametric closed tests; statistic gates with
$\varepsilon_{\mathrm{o}}\in\{0.50,0.30,0.15,0.10,0.05\}$; confidence-bound gates with
$m\in\{0.05,0.10,0.20\}$; the influence condition with $e\in\{0,0.105\}$ ($e=0.105$ requires an
estimated hazard ratio below 0.90); the interaction-test criterion with $\gamma=0.10$ and the
supportive criterion with planned power $0.8$ and $\beta_{\mathrm{SP}}=0.2$, the values used by
\citet{AloshHuqueKoch2015} and \citet{KochSchwartz2014}; and the procedure of \citet{SongChi2007}
adapted to one-sided level 0.025 (Web Appendices~B and~C).

The asymptotic operating characteristics were computed exactly for $\pi\in\{0.3,0.4,0.5,0.6,0.7\}$
and $D\in\{200,360,600,1000\}$; suprema over $\theta_{+}$ are numerical maxima over a grid with local
refinement, together with the limit $\theta_{+}\to\infty$ (Web Appendix~B). Finite-sample behavior
was assessed by Monte Carlo simulation of time-to-event data: exponential control arm with median
12 months, uniform accrual over 24 months, $N=\lceil 1.5D\rceil$ patients, 1:1 randomization and
analysis at the $D$th event, for $\pi\in\{0.3,0.5,0.7\}$, $D\in\{200,360,600\}$ and eight effect
configurations (\res{NSimBone} replicates per scenario). Robustness scenarios used Weibull event
times, a three-month delay of the effect in $\Splus$ or in $\Sminus$, and 5\% annual dropout; a
further $\res{NScenBfour}$ scenarios placed the parameters on the boundaries of $H_F$ and $H_{+}$ to
check the strong FWER ($\res{NSimBfour}$ replicates each), and data drawn from
model~\eqref{eq:model} validated the conditional inference where it is exact (Web Appendix~F).

\paragraph{Time-to-event implementation.}\label{sec:tte}
Scenarios are specified by $\beta_j$. Design calculations use the working approximation
$Z_j\approx N(m_jv_j^{-1/2},1)$, where $m_j$ is the expected log-rank score and $v_j=d_j/4$, with
$d_j$ the expected number of events in stratum $j$ at the expected analysis time; the total number
of events $D$ is fixed, whereas its split between the strata is random and depends on the effects.
The analysis uses the observed stratum log-rank statistics $Z_j=U_j/V_j^{1/2}$ and variances
$V_j$, with $\rho=\{V_{+}/(V_{+}+V_{-})\}^{1/2}$. The log-rank effect $\eta_j=m_j/v_j$ has the sign
of $\beta_j$ under proportional hazards and is close to it for small effects, but the two are not
equal, and the boundary of $H_F$ is defined by a zero expected stratified score, $m_{+}+m_{-}=0$
(Web Appendix~E). The error rates are evaluated against the sign of $\beta_{-}$ and against
$\beta_{-}\ge\Delta$, and the inference for the marker-negative effect against $\beta_{-}$, with
$\eta_{-}$ as a sensitivity target.

\subsection{Results}

\paragraph{Misattribution error rates.}
Without a gate the supremum of the over-labeling rate was $\res{SupEoverNoGate}$ for every
closed test, while the strong FWER did not exceed $\res{MaxFWERClosed}$ for any closed
procedure (Table~\ref{tab:sup}). Statistic gates attained their targets
$\bar\varepsilon_{\mathrm{o}}=1-\Phi(g)$. With $\varepsilon_{\mathrm{o}}=0.20$ the
under-labeling supremum was $\res{SupEunderPrimary}$ at $\pi=0.5$ and $D=360$, the bound of
Theorem~\ref{thm:bound}; without a gate it was $\res{SupEunderNoGate}$. Of the
$\res{NGateConfigs}$ combinations of $(\pi,D)$ and statistic gate, the $\res{NGateAttain}$ that
satisfy the condition of Theorem~\ref{thm:attain} attained the bound to within
$\res{MaxGapAttain}$; in the others $\bar\varepsilon_{\mathrm{u}}(0.2)$ exceeded the bound by at most
$\res{MaxGapNoAttain}$, and over all \res{NFrontier} combinations of $(\pi,D,w_F,g)$ it never fell
below it. Restricted to $\mathrm{HR}_{+}\ge\res{HRcap}$ at $\theta_{-}=\Delta$, the under-labeling
supremum of the primary gate at $\pi=0.5$ and $D=360$ was $\res{SupEunderPrimaryCap}$, unchanged, as
for every statistic gate at this information (Web Table~6); over all $\res{NGateConfigs}$
statistic-gate configurations the restriction lowered the supremum by at most $\res{MaxCapGap}$, at
$\pi=\res{CapGapMaxPi}$, $D=\res{CapGapMaxD}$ and $\varepsilon_{\mathrm{o}}=\res{CapGapMaxEps}$
(from $\res{CapGapMaxUnres}$ to $\res{CapGapMaxRes}$; Web Appendix~B).

\begin{figure}[t]
  \centering
  \IfFileExists{figures/fig_frontier.pdf}{\includegraphics[width=\textwidth]{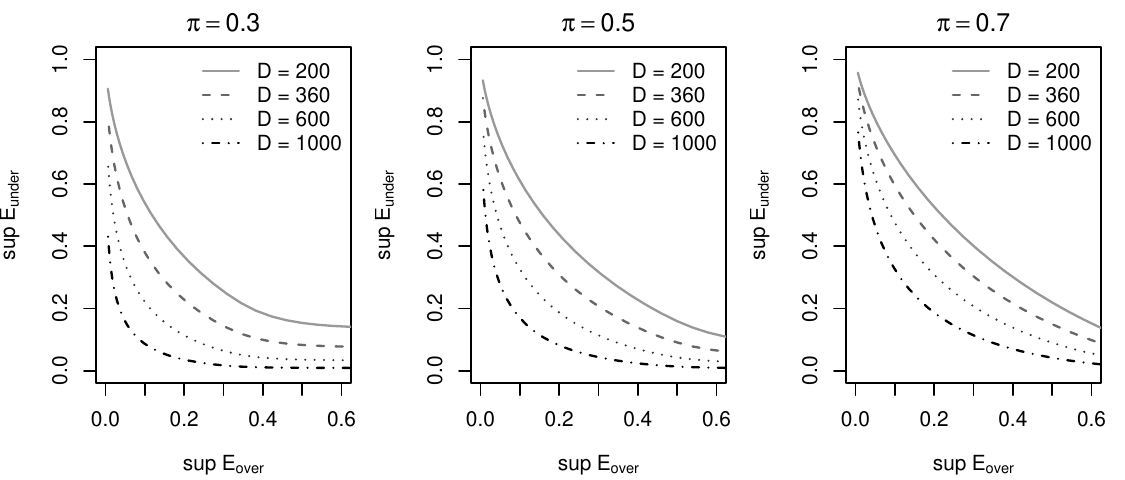}}{%
    \fbox{\texttt{figures/fig\_frontier.pdf} not generated -- run make tables}}
  \caption{Trade-off between $\bar\varepsilon_{\mathrm{o}}$ and
  $\bar\varepsilon_{\mathrm{u}}(0.2)$ for the gated parametric closed test ($w_F=0.5$) as the gate $g$
  varies, by prevalence and number of events.}
  \label{fig:frontier}
  \par\medskip\noindent{\small Alt text: Three line plots, one for each prevalence (0.3, 0.5, 0.7).
  Each plot shows the supremum of the under-labeling rate against the supremum of the
  over-labeling rate, with one decreasing curve for each number of events; curves for more events
  lie closer to the origin.}
\end{figure}

The comparators behave as Proposition~\ref{prop:gates} predicts. The confidence-bound gate with
$m=0.20$, whose nominal level is $0.025$, had $\bar\varepsilon_{\mathrm{o}}=\res{SupEoverLCBmTwenty}$
for the criterion $\theta_{-}\le 0$. The influence condition with $e=0.105$ and the supportive
criterion lie on the trade-off curve of the statistic gates, with
$(\bar\varepsilon_{\mathrm{o}},\bar\varepsilon_{\mathrm{u}})=(\res{SupEoverMillenE},\res{SupEunderMillenE})$
and $(\res{SupEoverKS},\res{SupEunderKS})$, at positions fixed by $e$ or by the planned power rather
than by a stated tolerance. The interaction-test criterion had
$\bar\varepsilon_{\mathrm{o}}=\res{SupEoverInteraction}$ but
$\bar\varepsilon_{\mathrm{u}}=\res{SupEunderInteraction}$ in the limit $\theta_{+}\to\infty$
($\res{SupEunderInteractionCap}$ for $\mathrm{HR}_{+}\ge\res{HRcap}$). The probability of an $\Splus$
label under $\theta_{+}\le 0$ did not exceed $\res{MaxWrongS}$ for any closed procedure, as
Proposition~\ref{prop:fwer} requires. Figure~\ref{fig:frontier} shows that the trade-off curve
moves toward the origin as the information in $\Sminus$ grows, through more events or a lower
prevalence; when $g\ge g_{\min}(\rho)$ the intersection weight $w_F$ does not change the error pair
(Theorem~\ref{thm:attain}(i)), and outside the condition it changes the excess over the limit $\Phi(g-\delta)$ (Web Appendix~B).

Table~\ref{tab:djoint} sets the events needed for the two error rates against those needed for
power. When the condition of Theorem~\ref{thm:attain} holds, the \rev{numerically determined}
requirement equals the bound of Corollary~\ref{cor:info}; at $\pi=0.1$ with $\varepsilon_{\mathrm{o}}=0.20$, where it
fails, $\res{DjointOneTwenty}$ events are needed instead of $\res{DlbOneTwenty}$ \rev{(at the bound
alone the under-labeling rate of the gated test is $\res{EunderLbOneTwenty}$)}, and the sufficient
number from Theorem~\ref{thm:attain}(ii)\rev{, $\res{DubOneTwenty}$, which plans with
$g_{\min}(\rho)$ in place of $g$ while the trial keeps the gate $g$,} exceeds the numerically
determined one by a factor of at most
$\res{MaxRatioUbJoint}$ in Table~\ref{tab:djoint} ($\res{MaxRatioUbJointAll}$ in Web Table~4). At $\pi=0.5$ and $\varepsilon_{\mathrm{o}}=\varepsilon_{\mathrm{u}}=0.20$ the
error rates require $\res{DjointHalfTwenty}$ events, whereas a probability 0.8 of a full-population
label under a common hazard ratio of $\res{HRThetaStar}$ requires $\res{DpowerHalfTwenty}$ with the
gate and $\res{DpowerNoGateHalf}$ without. Wider tolerances or a larger margin reduce the
requirement quickly: $(\varepsilon_{\mathrm{o}},\varepsilon_{\mathrm{u}})=(0.20,0.30)$ needs
$\res{DjointHalfTwentyThirty}$ events and $(0.20,0.20)$ with $\Delta=0.3$ needs
$\res{DjointHalfTwentyDthree}$ (Web Table~4).

\paragraph{Time-to-event simulation.}
Table~\ref{tab:oc} reproduces the motivating situation. When $\mathrm{HR}_{+}=0.61$ and
$\Sminus$ does not benefit, the ungated closed test labels the full population with probability
$\res{OcNoGateFkThree}$; with the primary gate this falls to $\res{OcGateFkThree}$, and in
$\res{OcGateFsKThree}$ of trials $H_F$ is rejected but the gate fails, so that these trials receive
an $\Splus$ label when $H_{+}$ is also rejected and no label otherwise. The latter outcome
requires $Z_F>z_{1-\alpha}$, $Z_{+}\le z_{1-\alpha}$ and $Z_{-}\le g$, hence
$g_{\min}(\rho)<Z_{-}\le g$, which is possible only when $g>g_{\min}(\rho)$; it was observed in none
of the \res{NSimBone} replicates of any of the 72 scenarios. A further 16 scenarios at $\pi=0.1$ (Web Table~7), where the condition of
Theorem~\ref{thm:attain}(i) fails at the planned $\rho^2=\pi$, describe the small-subgroup case:
$\Sminus$ carries most of the information in $Z_F$, so over-labeling is low even without a gate
($\res{BtenNoGateFkThreeD360}$ at $D=360$, $\mathrm{HR}_{+}=0.61$), the gate had little effect, and
the frequent no-label outcome ($\res{BtenGateNoneKFiveD360}$ at $\mathrm{HR}_{-}=0.82$) reflects
non-rejection of $H_F$; the outcome with $H_F$ rejected and no label was not observed there either. Under a common hazard ratio of 0.70
the probability of a full-population label is $\res{OcNoGateFkSeven}$ without and
$\res{OcGateFkSeven}$ with the gate. When $\Sminus$ has the meaningful effect
($\mathrm{HR}_{-}=0.82$) the $\Splus$-only label rises from $\res{OcNoGateSkFive}$ to
$\res{OcGateSkFive}$, the price of the over-labeling control. Under the global null the FWER pooled
over the nine $(\pi,D)$ settings was $\res{FWERNullPooled}$ (Monte Carlo SE
$\res{FWERNullPooledSE}$), a small finite-sample excess of the log-rank statistics rather than a
property of the gate, which does not change rejections; at the boundaries of the null hypotheses
the largest estimated FWER of the parametric closed test was $\res{FWERBfourParamMax}$ (Monte
Carlo SE $\res{FWERBfourParamMaxSE}$; Web Table~2), and among these boundary scenarios excesses
over $0.025$ of more than two standard errors occurred only for $D\le\res{BfourAboveAlphaMaxD}$
(under the global null, the nine estimates ranged from $\res{FWERNullMin}$ to $\res{FWERNullMax}$). Evaluated at the simulated mean
information, the asymptotic decision probabilities agreed with the simulation to within
$\res{MaxAbsDiffObs}$; robustness scenarios left the conclusions unchanged (Web Appendix~F).

\paragraph{Inference for the marker-negative effect.}
After a full-population label the naive estimate was biased upwards: when $\beta_{+}>0$ and
$\beta_{-}=0$ its conditional median bias was between $\res{MedBiasNaiveMin}$ and
$\res{MedBiasNaiveMax}$, and the naive lower bound covered $\beta_{-}$ in only $\res{CovNaiveMin}$ to
$\res{CovNaiveMax}$ of labeled trials over all scenarios (Table~\ref{tab:est} for $\pi=0.5$, $D=360$). With data drawn from
model~\eqref{eq:model} the selective bound had pooled coverage $\res{NormCovPooled}$ (Monte Carlo SE
$\res{NormCovPooledSE}$), as Proposition~\ref{prop:selective} states. In the time-to-event
simulation it is approximate: across the $\res{NScenEst}$ scenarios (all $\pi$ and $D$) with at least 100
full-population labels the coverage of $\beta_{-}$ ranged from $\res{CovExactMin}$ to
$\res{CovExactMax}$ (pooled $\res{CovPooled}$, Monte Carlo SE $\res{CovPooledSE}$), with a similar
shortfall against $\eta_{-}$ and a sensitivity to the information scale (Web Appendix~F); the
shortfall is small compared with that of the naive bound. $\Prob(\text{CMUE}>\beta_{-}\mid\Lab=F)$
ranged from $\res{PCmueMin}$ to $\res{PCmueMax}$, and the approximate version that replaces
$\mu_{+}$ by $Z_{+}$ had coverage as low as $\res{CovPluginMinNullPlus}$ when $\beta_{+}=0$.
Validity costs precision: when $\Sminus$ had a meaningful effect, the conditional upper bound for
the marker-negative hazard ratio was below 1 in $\res{PUcbOneExactMin}$ to $\res{PUcbOneExactMax}$
of labeled trials, against $\res{PUcbOneNaiveMin}$ to $\res{PUcbOneNaiveMax}$ for the naive bound.

\begin{table}[t]
  \centering\small
  \caption{Suprema of the misattribution error rates and the FWER, and label probabilities
  ($\pi=0.5$, $D=360$, $\Delta=0.2$; normal model, exact computation). $\bar\varepsilon_{\mathrm{o}}$
  and $\bar\varepsilon_{\mathrm{u}}(0.2)$: worst-case over- and under-labeling rates; the hazard
  ratio at which the under-labeling supremum is attained, the supremum restricted to
  $\mathrm{HR}_{+}\ge\res{HRcap}$ and the probability of no label are in Web Table~6. ``common'': both strata with hazard ratio $\res{HRThetaStar}$;
  ``$S_+$ only'': $\mathrm{HR}_{+}=\res{HRThetaStar}$ and no effect in $\Sminus$.}
  \label{tab:sup}
  \resizebox{\textwidth}{!}{\input{tables/tab_sup_main.tex}}
\end{table}

\begin{table}[t]
  \centering\small
  \caption{Events required for joint control of the misattribution error rates and for power
  (closed parametric test, $w_F=0.5$, statistic gate $g=z_{1-\varepsilon_{\mathrm{o}}}$,
  $\Delta=0.2$; normal model with $I_j=d_j/4$; all entries are the smallest integers that meet the
    requirement). ``$d_-$ bound'' and ``$D$ bound'': marker-negative and total events from
  Corollary~1 (the total is computed from the unrounded $d_-$); ``$D$ Thm.~2(ii)'': total events sufficient by Theorem~2(ii); ``$D$ errors'': smallest
  $D$ with $\bar\varepsilon_{\mathrm{u}}(\Delta)\le\varepsilon_{\mathrm{u}}$ (numerical maximum over
  $\theta_{+}$); ``$D$ power'': smallest $D$ with
  $\Prob(\text{label }F)\ge 0.8$ under a common hazard ratio $\res{HRThetaStar}$, with and without the
  gate.}
  \label{tab:djoint}
  \resizebox{\textwidth}{!}{\input{tables/tab_djoint.tex}}
\end{table}

\begin{table}[t]
  \centering\small
  \caption{Label probabilities in the time-to-event simulation ($\pi=0.5$, $D=360$; parametric
  closed test without and with the primary gate; Monte Carlo SE in parentheses). ``none'': no
  label; the outcome ``$H_F$ rejected, gate failed and $H_{+}$ not rejected'' occurred in no
  replicate of any of the 72 scenarios.}
  \label{tab:oc}
  \resizebox{\textwidth}{!}{\input{tables/tab_oc_b1.tex}}
\end{table}

\begin{table}[t]
  \centering\small
  \caption{Inference for the negative log hazard ratio $\beta_{-}=-\log\mathrm{HR}_{-}$ in $\Sminus$ conditional on a
  full-population label (time-to-event simulation, $\pi=0.5$, $D=360$; scenarios with at least 100
  labels; Monte Carlo SE of the probabilities in parentheses). (a) Median bias of the naive
  estimate and of the CMUE, and probability that the CMUE exceeds $\beta_{-}$. (b) Coverage of the one-sided 97.5\% lower
  bound for $\beta_{-}$: naive, with $\mu_{+}$ replaced by $Z_{+}$ (plug-in), and conditional on $Z_{+}$
  (Section~4; exact in the normal model, approximate here); ``P(UB $<1$)'': probability that the
  conditional 97.5\% upper bound for the hazard ratio is below 1.}
  \label{tab:est}
  \medskip(a) Estimation\par\smallskip
  \input{tables/tab_estimation_a.tex}
  \par\medskip(b) Coverage of the lower bound for $\beta_{-}$\par\smallskip
  \input{tables/tab_estimation_b.tex}
\end{table}

\section{Illustration}\label{sec:illustration}

PROpel \citep{Clarke2022,Saad2023} compared olaparib plus abiraterone with placebo plus
abiraterone in metastatic castration-resistant prostate cancer; radiographic progression-free survival (rPFS) in the
intention-to-treat population was the primary endpoint, and the overall result was significant
\citep{AstraZeneca2023Briefing}. The advisory committee discussed whether the indication should be
restricted to patients with a BRCA mutation \citep{ODAC2023PROpel}, and the approved indication was
restricted to BRCA-mutated (BRCAm) disease \citep{FDA2023OlaparibApproval}. The trial was neither
designed nor analyzed with the rule of this paper; we use its published design parameters and
summary statistics only to show what the design and the reporting would have been had the rule
been prespecified. We
take $\Splus$ to be BRCAm disease and $\Sminus$ the 711 patients without a demonstrated BRCA
mutation, the population that a BRCAm-restricted label excludes: 427 with non-BRCAm status
confirmed by circulating tumor DNA and tissue testing and 284 whose status could not be determined
\citep{FDA2023BriefingDocument}. Two simplifications are made: the primary analysis of rPFS was an interim analysis of a group
sequential design, treated here as a single analysis with fixed information, and BRCAm was not a
prespecified stratum but a subgroup examined by the regulator. All inputs are listed with their
sources in Web Table~8 and the supplementary code.

\paragraph{Design.} Take the prevalence of BRCAm disease to be $\res{IllPi}$ (known here, but
unknown at the design stage of a trial not stratified by the marker), the planned $\res{IllD}$ rPFS
events, the design hazard ratio $\res{IllDesignHR}$ of the trial, one-sided $\alpha=0.025$ and
$\Delta=0.2$. Splitting the events in proportion to the prevalence, about $\res{IllDminus}$ are
expected in $\Sminus$, which meets the requirement of Corollary~\ref{cor:info} for
$\varepsilon_{\mathrm{o}}=\varepsilon_{\mathrm{u}}=0.20$ ($\res{DminusReqTwenty}$ events). The
primary gate has $\bar\varepsilon_{\mathrm{u}}(0.2)=\res{IllSupEunderPrimary}$, slightly above the
bound of Theorem~\ref{thm:bound} because the condition of Theorem~\ref{thm:attain} fails at this
small prevalence (Table~\ref{tab:illustration}). When the benefit is confined to BRCAm patients with
the observed hazard ratio, the closed test without a gate labels the full population with
probability $\res{IllSplusOnlyFNoGate}$, and the primary gate reduces this to
$\res{IllSplusOnlyFPrimary}$; under the design hazard ratio in both strata the gate costs almost
nothing ($\res{IllHomogFPrimary}$ with and $\res{IllHomogFNoGate}$ without the gate).

\paragraph{Reporting.} Individual data are not available, so the stratum statistics are Wald
statistics reconstructed from the published hazard ratios and 95\% confidence intervals by BRCA
status \citep{FDA2023BriefingDocument}, with $Z_j=\hat\beta_j/\widehat{\mathrm{SE}}_j$ and
$I_j=\widehat{\mathrm{SE}}_j^{-2}$, combined into $Z_F$ with these information weights; the subgroup
hazard ratios are unadjusted, and the normal approximation is rough in the small BRCAm stratum. For
rPFS, $Z_{+}=\res{IllZplusRPFS}$, $Z_{-}=\res{IllZminusRPFS}$ and $Z_F=\res{IllZFRPFS}$. The closed
test rejects both hypotheses and the gate is passed, so the primary procedure would label the full
population, as would every gate except the interaction criterion: $Z_{-}$ corresponds to a one-sided
$p$-value of $\res{IllPminusRPFS}$ in $\Sminus$, so the label is decided by the definition of
$\Sminus$, not by the choice of $\varepsilon_{\mathrm{o}}$. The naive estimate of the
marker-negative hazard ratio is $\res{IllHRNaive}$ with one-sided 97.5\% upper bound
$\res{IllHRUCBnaive}$, which would exclude the absence of benefit. Conditionally on the labeling
decision, the CMUE is $\res{IllHRCMUE}$ and the selective upper bound is $\res{IllHRUCBsel}$: once the
decision is taken into account, the data no longer exclude the absence of benefit in patients
without a demonstrated BRCA mutation. This is information for the label, not a different decision, and it describes the reporting
had the rule been prespecified; it does not question the published confidence interval, which was
not conditional on a labeling rule.

Restricting the analysis to the $\res{IllNFullConf}$ patients with known BRCA status, with
$\Sminus$ the 427 confirmed non-BRCAm patients, concerns a different full population that excludes
the patients with undetermined status. The primary gate is again passed, but the selective upper
bound for the hazard ratio is $\res{IllHRUCBselConf}$, and the gate with
$\varepsilon_{\mathrm{o}}=0.10$ gives the label \res{IllDecTenConf}. The patients with undetermined
status had a hazard ratio of $\res{IllHRUndet}$, more favorable than the confirmed non-BRCAm stratum;
if some of them carry an undetected mutation, their inclusion in $\Sminus$ transfers part of the
$\Splus$ effect to the apparent marker-negative effect (Web Appendix~F), so the design has to state
in advance to which population such patients belong. For overall survival $H_F$ is not rejected
($Z_F=\res{IllZFOS}$), and every procedure labels $\Splus$ only. The rule applied to rPFS in $F$ would have labeled the full population, whereas the approved
indication was restricted to BRCAm disease: the regulatory assessment focused on the confirmed
non-BRCAm patients, in whom the overall survival hazard ratio was $\res{IllHROSConf}$, and weighed
evidence beyond the single endpoint and population to which the rule applies.

\begin{table}[t]
  \centering\small
  \caption{Worked example based on the published design and summary statistics of PROpel
  ($\Splus$: BRCAm; $\Sminus$: no demonstrated BRCA mutation). (a) Design ($\Delta=0.2$; ``common
  HR'': hazard ratio of the design alternative in both strata; ``BRCAm only'': observed BRCAm hazard
  ratio and no effect in $\Sminus$). (b) Labels from the published summaries, using Wald statistics
  reconstructed from the hazard ratios and confidence intervals, and the conditional one-sided
  97.5\% upper bound (UB) for the marker-negative hazard ratio after a full-population label: rPFS in
  the full population of 796 patients ($F$) and in the 512 patients with known status
  ($F_{\mathrm{conf}}$, with $\Sminus$ the confirmed non-BRCAm patients), and overall survival in $F$.}
  \label{tab:illustration}
  \setlength{\tabcolsep}{4pt}
  \medskip(a) Design\par\smallskip
  \input{tables/tab_illustration_a.tex}
  \par\medskip(b) Reporting\par\smallskip
  \input{tables/tab_illustration_b.tex}
\end{table}

\section{Discussion}\label{sec:discussion}

A significant result in the full population and a correct label population are different
achievements. Closed testing controls the first; the second requires an explicit statement of
how often the label may extend to marker-negative patients who do not benefit and how often it
may exclude patients who do. We have defined these two rates, shown that FWER control places no
bound on the first, derived the information that the marker-negative stratum needs for both to be
small under any rule that issues a label when the subgroup effect is large, and given a condition under which the gated closed test, the
consistency criterion of \citet{AloshHuqueKoch2015}, attains this bound. The bound is a design
requirement on the number of marker-negative events, which can be much larger than the number
needed for power (Table~\ref{tab:djoint}).

The gate does not change which hypotheses are rejected, so the power of the closed test to reject
the full-population hypothesis is that of the ungated test; what the gate costs is part of the
probability of the full-population label when the effect is common to both strata. In the
simulation with a common hazard ratio of 0.70 at $\pi=0.5$ and $D=360$, this probability was
$\res{OcNoGateFkSeven}$ without and $\res{OcGateFkSeven}$ with the primary gate, and a probability of 0.8 required $\res{DreqNoGateHalf}$ and $\res{DreqPrimaryHalf}$ events (Web Table~3). The effect is modest in this setting and grows with the prevalence and with a stricter
tolerance (at $\pi=0.7$, $\res{DreqNoGateSeven}$ events without the gate against
$\res{DreqPrimarySeven}$ with $\varepsilon_{\mathrm{o}}=0.20$; Web Table~3); requiring accurate
attribution in both directions raises the marker-negative information requirement far more
(Table~\ref{tab:djoint}).

The two tolerated rates are regulatory and clinical quantities, and the procedure takes them as
inputs. A rule that requires only a favorable point estimate in $\Sminus$ corresponds, in this
model, to a tolerated over-labeling rate of 0.5; the value 0.20 used as the primary setting here
is an illustration, not a recommendation. The choice depends on the toxicity of the treatment \citep{AloshHuqueKoch2015}, on the
alternatives available to marker-negative patients and on the reliability of the assay. A natural division is for the regulator to set the
tolerated over-labeling rate and for the sponsor to set the tolerated under-labeling rate;
Table~\ref{tab:djoint} and Web Table~4 then give the number of events. When the required number is beyond reach, a design can control over-labeling alone or restrict
the trial to the subgroup from the outset. The absence of benefit is the criterion here because a
tolerated effect $\delta_0$ is a clinical input that varies between settings (Section~\ref{sec:errors}).

When $H_F$ is rejected, the gate fails and $H_{+}$ is not rejected, the procedure returns no
label; this requires $g>g_{\min}(\rho)$, was not observed in the simulation, and any other action
in this case would be a different decision rule outside the guarantees above. The under-labeling
rate does not count this outcome, although no label is also a loss for marker-negative
patients who benefit, so we report its probability alongside the error rates; a formulation with
losses for all three outcomes would combine them \citep{GrafPoschKoenig2015}.

The results have three limits. The guarantees concern a prespecified single analysis with
fixed information\rev{, and they do not carry over to a group-sequential design by applying the
same gate at each analysis. Applying the gate at a data-dependent stopping time requires sequential
calibration of the gates, in the manner of error spending, and selective inference that
conditions on the stopping rule.} The gate controls the error for the population as classified: when a
fraction $q$ of the patients classified as marker-negative truly belong to $\Splus$, the
over-labeling rate of the primary gate rises from $\res{MisQZeroHalfHRhalf}$ to
$\res{MisQTenHalfHRhalf}$ and $\res{MisQTwentyHalfHRhalf}$ for $q=0.1$ and $0.2$
($\mathrm{HR}_{+}=0.5$, $\pi=0.5$, $D=360$; Web Table~5), which argues for keeping truly
marker-positive patients out of the marker-negative stratum. Finally, the guarantees are exact
for the normal model; in event-driven trials the design uses the working approximation of
Section~\ref{sec:tte}, whose operating characteristics are those of Section~\ref{sec:sim} and
Web Appendix~F.

In summary, the two misattribution error rates make explicit a question that FWER control
leaves open, in whom the treatment is labeled; the information bound shows that the answer rests
on the marker-negative stratum alone; the gated closed test, a criterion already in use, attains
the bound \rev{under the condition of Theorem~\ref{thm:attain}(i)} without touching the hypothesis tests; and the conditional inference states what the
data say about marker-negative patients once the label has been decided.

\section*{Acknowledgments}

\section*{Funding and Conflict of Interest Statement}
This research received no external funding. The authors have declared no conflict of interest.

\section*{Declaration of Generative AI Use}
Claude Fable 5.1 (Anthropic) was used to assist with language editing of the manuscript and with
code review. The authors verified all generated suggestions and take full responsibility for the
manuscript and the reported results.

\section*{Data Availability Statement}
This is a simulation study and involved no patient data; the worked example uses published
summary statistics (Web Table~8). The R code and results that reproduce all computations, tables
and figures are provided as a reproducibility archive in the Supplementary Material and are
maintained at \url{https://github.com/kentaro0927/labeling_error_enrichment}; the repository is
private during review and will be made public upon acceptance, with a release archived on
Zenodo under a DOI.

\section*{Supplementary Material}
Web Appendices A--F, Web Tables 1--8 and the reproducibility archive \rev{are submitted with
this manuscript}.

\bibliographystyle{plainnat}
\bibliography{refs-manual}

\end{document}

%% file: results-macros.tex
\makeatletter
\newcommand{\resdef}[2]{\expandafter\gdef\csname res@#1\endcsname{#2}}
\newcommand{\res}[1]{\ifcsname res@#1\endcsname\csname res@#1\endcsname
  \else\textbf{??#1}\PackageWarning{results}{Result `#1' undefined -- run make tables}\fi}
\makeatother
\newcommand{\genfile}[1]{\IfFileExists{#1}{\input{#1}}{%
  \fbox{\texttt{\detokenize{#1}} not generated -- run make tables}}}
\InputIfFileExists{generated/numbers.tex}{}{C
  \typeout{WARNING: generated/numbers.tex missing -- run make tables}}

%% file: generated/numbers.tex
\resdef{HRcap}{0.4}
\resdef{MaxCapGap}{0.056}
\resdef{CapGapMaxPi}{0.3}
\resdef{CapGapMaxD}{200}
\resdef{CapGapMaxEps}{0.05}
\resdef{CapGapMaxUnres}{0.678}
\resdef{CapGapMaxRes}{0.622}
\resdef{SupEunderPrimaryCap}{0.309}
\resdef{SupEunderInteractionCap}{0.983}
\resdef{SupEoverNoGate}{1.000}
\resdef{SupEunderPrimary}{0.309}
\resdef{SupEunderInteraction}{1.000}
\resdef{SupEoverLCBmTwenty}{0.268}
\resdef{DjointHalfTwentyDthree}{252}
\resdef{DjointHalfTwentyThirty}{374}
\resdef{MaxRatioUbJoint}{1.70}
\resdef{MaxRatioUbJointAll}{1.92}
\resdef{DjointHalfTwenty}{567}
\resdef{DpowerHalfTwenty}{307}
\resdef{DpowerNoGateHalf}{281}
\resdef{AttainThrHalf}{0.812}
\resdef{AttainThrOne}{1.413}
\resdef{AttainThrThree}{1.060}
\resdef{DjointOneTwenty}{332}
\resdef{DlbOneTwenty}{315}
\resdef{NSimBone}{20,000}
\resdef{CovExactMin}{0.954}
\resdef{CovExactMax}{0.988}
\resdef{PCmueMin}{0.451}
\resdef{PCmueMax}{0.556}
\resdef{NScenEst}{69}
\resdef{CovPluginMinNullPlus}{0.913}
\resdef{CovNaiveMin}{0.702}
\resdef{CovNaiveMax}{0.874}
\resdef{MedBiasNaiveMin}{0.13}
\resdef{MedBiasNaiveMax}{0.35}
\resdef{CovPooled}{0.9728}
\resdef{CovPooledSE}{0.0002}
\resdef{PUcbOneExactMin}{0.062}
\resdef{PUcbOneExactMax}{0.821}
\resdef{PUcbOneNaiveMin}{0.280}
\resdef{PUcbOneNaiveMax}{0.966}
\resdef{SupEunderNoGate}{0.049}
\resdef{SupEoverMillenE}{0.241}
\resdef{SupEunderMillenE}{0.262}
\resdef{SupEoverKS}{0.127}
\resdef{SupEunderKS}{0.420}
\resdef{SupEoverInteraction}{0.114}
\resdef{MaxWrongS}{0.0235}
\resdef{NGateConfigs}{120}
\resdef{NGateAttain}{68}
\resdef{MaxGapAttain}{7\times 10^{-16}}
\resdef{MaxGapNoAttain}{0.035}
\resdef{MaxFWERClosed}{0.0250}
\resdef{NFrontier}{6,480}
\resdef{DreqNoGateHalf}{281}
\resdef{DreqPrimaryHalf}{307}
\resdef{DreqNoGateSeven}{273}
\resdef{DreqPrimarySeven}{373}
\resdef{OcNoGateFkThree}{0.581}
\resdef{OcGateFkThree}{0.184}
\resdef{OcGateFsKThree}{0.397}
\resdef{OcNoGateFkSeven}{0.895}
\resdef{OcGateFkSeven}{0.864}
\resdef{OcNoGateSkFive}{0.047}
\resdef{OcGateSkFive}{0.176}
\resdef{FWERNullPooled}{0.0258}
\resdef{FWERNullPooledSE}{0.0004}
\resdef{FWERNullMin}{0.0227}
\resdef{FWERNullMax}{0.0276}
\resdef{MaxAbsDiffObs}{0.012}
\resdef{BtenNoGateFkThreeD360}{0.042}
\resdef{BtenGateNoneKFiveD360}{0.536}
\resdef{NScenBfour}{50}
\resdef{NSimBfour}{20,000}
\resdef{FWERBfourParamMax}{0.0284}
\resdef{FWERBfourParamMaxSE}{0.0012}
\resdef{BfourAboveAlphaMaxD}{200}
\resdef{IllPi}{0.107}
\resdef{IllD}{379}
\resdef{IllDminus}{339}
\resdef{IllSupEunderPrimary}{0.168}
\resdef{IllSplusOnlyFNoGate}{0.316}
\resdef{IllSplusOnlyFPrimary}{0.192}
\resdef{IllHomogFNoGate}{0.938}
\resdef{IllHomogFPrimary}{0.938}
\resdef{IllZplusRPFS}{4.16}
\resdef{IllZminusRPFS}{2.43}
\resdef{IllZFRPFS}{3.57}
\resdef{IllHRNaive}{0.77}
\resdef{IllHRUCBnaive}{0.95}
\resdef{IllHRCMUE}{0.78}
\resdef{IllHRUCBsel}{1.03}
\resdef{IllZFOS}{1.74}
\resdef{IllNFullConf}{512}
\resdef{IllPminusRPFS}{0.008}
\resdef{IllDesignHR}{0.68}
\resdef{IllHRUndet}{0.66}
\resdef{IllHROSConf}{1.06}
\resdef{IllHRUCBselConf}{3.08}
\resdef{IllDecTenConf}{$S_+$}
\resdef{NormCovPooled}{0.9756}
\resdef{NormCovPooledSE}{0.0007}
\resdef{MisQZeroHalfHRhalf}{0.199}
\resdef{MisQTenHalfHRhalf}{0.352}
\resdef{MisQTwentyHalfHRhalf}{0.534}
\resdef{DminusReqTwenty}{284}
\resdef{DminusReqTen}{657}
\resdef{PrimaryGate}{0.842}
\resdef{HRDeltaMin}{0.82}
\resdef{HRThetaStar}{0.70}

%% file: tables/tab_sup_main.tex
\begin{tabular}{lrrrrr}
\toprule
Procedure & $\bar\varepsilon_{\mathrm{o}}$ & $\bar\varepsilon_{\mathrm{u}}(0.2)$ & P($F$), common & P(any label), $S_+$ only & $\sup$ FWER \\
\midrule
Closed, parametric (no gate) & 1.000 & 0.049 & 0.892 & 0.616 & 0.0250 \\
Gate $\varepsilon=0.50$ & 0.500 & 0.091 & 0.890 & 0.616 & 0.0250 \\
Gate $\varepsilon=0.30$ & 0.300 & 0.207 & 0.879 & 0.616 & 0.0250 \\
Gate $\varepsilon=0.20$ & 0.200 & 0.309 & 0.862 & 0.616 & 0.0250 \\
Gate $\varepsilon=0.15$ & 0.150 & 0.380 & 0.845 & 0.616 & 0.0250 \\
Gate $\varepsilon=0.10$ & 0.100 & 0.476 & 0.814 & 0.615 & 0.0250 \\
Gate $\varepsilon=0.05$ & 0.050 & 0.619 & 0.741 & 0.610 & 0.0250 \\
LCB gate $m=0.05$ & 0.052 & 0.611 & 0.746 & 0.610 & 0.0250 \\
LCB gate $m=0.10$ & 0.099 & 0.479 & 0.813 & 0.615 & 0.0250 \\
LCB gate $m=0.20$ & 0.268 & 0.235 & 0.875 & 0.616 & 0.0250 \\
Millen influence, $e=0$ & 0.500 & 0.091 & 0.890 & 0.616 & 0.0250 \\
Millen influence, $e=0.105$ & 0.241 & 0.262 & 0.870 & 0.616 & 0.0250 \\
Interaction test ($\gamma=0.10$) & 0.114 & 1.000 & 0.800 & 0.616 & 0.0250 \\
Song--Chi & 1.000 & 0.026 & 0.917 & 0.468 & 0.0250 \\
Koch--Schwartz supportive & 0.127 & 0.420 & 0.834 & 0.616 & 0.0250 \\
\bottomrule
\end{tabular}

%% file: tables/tab_djoint.tex
\begin{tabular}{rrrlrrrrrr}
\toprule
$\pi$ & $\varepsilon_{\mathrm{o}}$ & $\varepsilon_{\mathrm{u}}$ & $g\ge g_{\min}$ & $d_-$ bound & $D$ bound & $D$ Thm.~2(ii) & $D$ errors & $D$ power & $D$ power, no gate \\
\midrule
0.1 & 0.20 & 0.20 & no & 284 & 315 & 565 & 332 & 294 & 294 \\
0.1 & 0.10 & 0.20 & no & 451 & 501 & 565 & 501 & 295 & 294 \\
0.1 & 0.20 & 0.10 & no & 451 & 501 & 807 & 530 & 294 & 294 \\
0.1 & 0.10 & 0.10 & no & 657 & 730 & 807 & 730 & 295 & 294 \\
0.1 & 0.05 & 0.10 & yes & 857 & 952 & 952 & 952 & 299 & 294 \\
0.3 & 0.20 & 0.20 & no & 284 & 405 & 517 & 405 & 292 & 288 \\
0.3 & 0.10 & 0.20 & yes & 451 & 644 & 644 & 644 & 304 & 288 \\
0.3 & 0.20 & 0.10 & no & 451 & 644 & 783 & 644 & 292 & 288 \\
0.3 & 0.10 & 0.10 & yes & 657 & 939 & 939 & 939 & 304 & 288 \\
0.3 & 0.05 & 0.10 & yes & 857 & 1224 & 1224 & 1224 & 330 & 288 \\
0.5 & 0.20 & 0.20 & yes & 284 & 567 & 567 & 567 & 307 & 281 \\
0.5 & 0.10 & 0.20 & yes & 451 & 902 & 902 & 902 & 348 & 281 \\
0.5 & 0.20 & 0.10 & yes & 451 & 902 & 902 & 902 & 307 & 281 \\
0.5 & 0.10 & 0.10 & yes & 657 & 1314 & 1314 & 1314 & 348 & 281 \\
0.5 & 0.05 & 0.10 & yes & 857 & 1713 & 1713 & 1713 & 414 & 281 \\
0.7 & 0.20 & 0.20 & yes & 284 & 945 & 945 & 945 & 373 & 273 \\
0.7 & 0.10 & 0.20 & yes & 451 & 1503 & 1503 & 1503 & 493 & 273 \\
0.7 & 0.20 & 0.10 & yes & 451 & 1503 & 1503 & 1503 & 373 & 273 \\
0.7 & 0.10 & 0.10 & yes & 657 & 2190 & 2190 & 2190 & 493 & 273 \\
0.7 & 0.05 & 0.10 & yes & 857 & 2855 & 2855 & 2855 & 652 & 273 \\
\bottomrule
\end{tabular}

%% file: tables/tab_oc_b1.tex
\begin{tabular}{rrrrrrrr}
\toprule
HR$_+$ & HR$_-$ & No gate: $F$ & No gate: $S_+$ & Gate: $F$ & Gate: $S_+$ & Gate: none & FWER \\
\midrule
1.00 & 1.00 & 0.018 (0.001) & 0.009 (0.001) & 0.016 (0.001) & 0.012 (0.001) & 0.972 (0.001) & 0.0276 (0.0012) \\
0.70 & 1.00 & 0.350 (0.003) & 0.249 (0.003) & 0.144 (0.002) & 0.455 (0.004) & 0.400 (0.003) & 0.0000 (0.0000) \\
0.61 & 1.00 & 0.581 (0.003) & 0.282 (0.003) & 0.184 (0.003) & 0.679 (0.003) & 0.137 (0.002) & 0.0000 (0.0000) \\
0.61 & 1.22 & 0.194 (0.003) & 0.641 (0.003) & 0.011 (0.001) & 0.824 (0.003) & 0.166 (0.003) & 0.0000 (0.0000) \\
0.70 & 0.82 & 0.702 (0.003) & 0.047 (0.001) & 0.573 (0.003) & 0.176 (0.003) & 0.251 (0.003) & 0.0000 (0.0000) \\
0.61 & 0.82 & 0.885 (0.002) & 0.043 (0.001) & 0.667 (0.003) & 0.261 (0.003) & 0.072 (0.002) & 0.0000 (0.0000) \\
0.70 & 0.70 & 0.895 (0.002) & 0.005 (0.001) & 0.864 (0.002) & 0.036 (0.001) & 0.100 (0.002) & 0.0000 (0.0000) \\
1.00 & 0.82 & 0.106 (0.002) & 0.002 (0.000) & 0.103 (0.002) & 0.005 (0.000) & 0.892 (0.002) & 0.0230 (0.0011) \\
\bottomrule
\end{tabular}

%% file: tables/tab_estimation_a.tex
\begin{tabular}{rrrrrr}
\toprule
HR$_+$ & HR$_-$ & P(label $F$) & Median bias, naive & Median bias, CMUE & P(CMUE $>\beta_-$) \\
\midrule
1.00 & 1.00 & 0.016 & 0.291 & -0.017 & 0.476 (0.028) \\
0.70 & 1.00 & 0.144 & 0.201 & 0.002 & 0.502 (0.009) \\
0.61 & 1.00 & 0.184 & 0.191 & 0.003 & 0.504 (0.008) \\
0.61 & 1.22 & 0.011 & 0.358 & -0.025 & 0.470 (0.034) \\
0.70 & 0.82 & 0.573 & 0.080 & 0.004 & 0.508 (0.005) \\
0.61 & 0.82 & 0.667 & 0.063 & 0.001 & 0.502 (0.004) \\
0.70 & 0.70 & 0.864 & 0.028 & 0.004 & 0.509 (0.004) \\
1.00 & 0.82 & 0.103 & 0.185 & 0.004 & 0.504 (0.011) \\
\bottomrule
\end{tabular}

%% file: tables/tab_estimation_b.tex
\begin{tabular}{rrrrrr}
\toprule
HR$_+$ & HR$_-$ & Naive & Plug-in & Conditional & P(UB $<1$), conditional \\
\midrule
1.00 & 1.00 & 0.518 (0.028) & 0.916 (0.016) & 0.968 (0.010) & 0.032 (0.010) \\
0.70 & 1.00 & 0.830 (0.007) & 0.977 (0.003) & 0.977 (0.003) & 0.023 (0.003) \\
0.61 & 1.00 & 0.861 (0.006) & 0.978 (0.002) & 0.978 (0.002) & 0.022 (0.002) \\
0.61 & 1.22 & 0.000 (0.000) & 0.991 (0.007) & 0.986 (0.008) & 0.000 (0.000) \\
0.70 & 0.82 & 0.948 (0.002) & 0.972 (0.002) & 0.969 (0.002) & 0.159 (0.003) \\
0.61 & 0.82 & 0.960 (0.002) & 0.974 (0.001) & 0.972 (0.001) & 0.165 (0.003) \\
0.70 & 0.70 & 0.969 (0.001) & 0.975 (0.001) & 0.973 (0.001) & 0.430 (0.004) \\
1.00 & 0.82 & 0.838 (0.008) & 0.962 (0.004) & 0.975 (0.003) & 0.109 (0.007) \\
\bottomrule
\end{tabular}

%% file: tables/tab_illustration_a.tex
\begin{tabular}{lrrrr}
\toprule
Procedure & $\sup E_{\mathrm{over}}$ & $\sup E_{\mathrm{under}}$ & P($F$), common HR & P($F$), BRCAm only \\
\midrule
Closed, parametric (no gate) & 1.000 & 0.145 & 0.938 & 0.316 \\
Gate $\varepsilon=0.20$ & 0.200 & 0.168 & 0.938 & 0.192 \\
Gate $\varepsilon=0.10$ & 0.100 & 0.288 & 0.937 & 0.099 \\
Millen influence, $e=0.105$ & 0.167 & 0.192 & 0.938 & 0.164 \\
Interaction test ($\gamma=0.10$) & 0.019 & 1.000 & 0.843 & 0.000 \\
Koch--Schwartz supportive & 0.035 & 0.487 & 0.931 & 0.035 \\
\bottomrule
\end{tabular}

%% file: tables/tab_illustration_b.tex
\begin{tabular}{lrrrrr}
\toprule
Procedure & rPFS, $F$ & UB & rPFS, $F_{\mathrm{conf}}$ & UB & OS, $F$ \\
\midrule
Closed, parametric (no gate) & $F$ & 1.02 & $F$ & 1.69 & $S_+$ \\
Gate $\varepsilon=0.20$ & $F$ & 1.03 & $F$ & 3.08 & $S_+$ \\
Gate $\varepsilon=0.10$ & $F$ & 1.12 & $S_+$ & -- & $S_+$ \\
Millen influence, $e=0.105$ & $F$ & 1.05 & $F$ & 2.66 & $S_+$ \\
Interaction test ($\gamma=0.10$) & $S_+$ & -- & $S_+$ & -- & $S_+$ \\
Koch--Schwartz supportive & $F$ & 1.47 & $S_+$ & -- & $S_+$ \\
\bottomrule
\end{tabular}

%% file: refs-manual.bib
@article{Millen2012,
  author  = {Millen, Brian A. and Dmitrienko, Alex and Ruberg, Stephen and Shen, Lei},
  title   = {A statistical framework for decision making in confirmatory multipopulation tailoring clinical trials},
  journal = {Drug Information Journal},
  year    = {2012},
  volume  = {46},
  number  = {6},
  pages   = {647--656},
  doi     = {10.1177/0092861512454116}
}

@article{Millen2014,
  author  = {Millen, Brian A. and Dmitrienko, Alex and Song, Guochen},
  title   = {Bayesian assessment of the influence and interaction conditions in multipopulation tailoring clinical trials},
  journal = {Journal of Biopharmaceutical Statistics},
  year    = {2014},
  volume  = {24},
  number  = {1},
  pages   = {94--109},
  doi     = {10.1080/10543406.2013.856025}
}

@article{AloshHuqueKoch2015,
  author  = {Alosh, Mohamed and Huque, Mohammad F. and Koch, Gary G.},
  title   = {Statistical perspectives on subgroup analysis: testing for heterogeneity and evaluating error rate for the complementary subgroup},
  journal = {Journal of Biopharmaceutical Statistics},
  year    = {2015},
  volume  = {25},
  number  = {6},
  pages   = {1161--1178},
  doi     = {10.1080/10543406.2014.971169}
}

@article{KochSchwartz2014,
  author  = {Koch, Gary G. and Schwartz, Todd A.},
  title   = {An overview of statistical planning to address subgroups in confirmatory clinical trials},
  journal = {Journal of Biopharmaceutical Statistics},
  year    = {2014},
  volume  = {24},
  number  = {1},
  pages   = {72--93},
  doi     = {10.1080/10543406.2013.856021}
}

@article{SpiessensDebois2010,
  author  = {Spiessens, Bart and Debois, Muriel},
  title   = {Adjusted significance levels for subgroup analyses in clinical trials},
  journal = {Contemporary Clinical Trials},
  year    = {2010},
  volume  = {31},
  number  = {6},
  pages   = {647--656},
  doi     = {10.1016/j.cct.2010.08.011}
}

@article{SongChi2007,
  author  = {Song, Yang and Chi, George Y. H.},
  title   = {A method for testing a prespecified subgroup in clinical trials},
  journal = {Statistics in Medicine},
  year    = {2007},
  volume  = {26},
  number  = {19},
  pages   = {3535--3549},
  doi     = {10.1002/sim.2825}
}

@article{AloshHuque2009,
  author  = {Alosh, Mohamed and Huque, Mohammad F.},
  title   = {A flexible strategy for testing subgroups and overall population},
  journal = {Statistics in Medicine},
  year    = {2009},
  volume  = {28},
  pages   = {3--23},
  doi     = {10.1002/sim.3461}
}

@misc{FDA2019Enrichment,
  author       = {{U.S. Food and Drug Administration}},
  title        = {{Enrichment Strategies for Clinical Trials to Support Determination of Effectiveness of Human Drugs and Biological Products: Guidance for Industry}},
  howpublished = {Center for Drug Evaluation and Research and Center for Biologics Evaluation and Research, Silver Spring, MD},
  year         = {2019},
  month        = mar
}

@misc{ODAC2023PROpel,
  author       = {{U.S. Food and Drug Administration}},
  title        = {{Oncologic Drugs Advisory Committee Meeting, April 28, 2023: NDA 208558/S-025, LYNPARZA (olaparib) in combination with abiraterone for metastatic castration-resistant prostate cancer}},
  howpublished = {Meeting materials, Center for Drug Evaluation and Research},
  year         = {2023}
}

@misc{FDA2023OlaparibApproval,
  author       = {{U.S. Food and Drug Administration}},
  title        = {{FDA approves olaparib with abiraterone and prednisone (or prednisolone) for BRCA-mutated metastatic castration-resistant prostate cancer}},
  howpublished = {Resources for Information, Approved Drugs},
  year         = {2023},
  month        = may,
  note         = {Announcement dated May 31, 2023}
}

@misc{AstraZeneca2023Briefing,
  author       = {{AstraZeneca}},
  title        = {{Lynparza (olaparib) in combination with abiraterone and prednisone or prednisolone for the treatment of adult patients with metastatic castration-resistant prostate cancer: Sponsor briefing document, Oncologic Drugs Advisory Committee meeting, 28 April 2023}},
  howpublished = {U.S. Food and Drug Administration},
  year         = {2023}
}

@article{Lee2016,
  author  = {Lee, Jason D. and Sun, Dennis L. and Sun, Yuekai and Taylor, Jonathan E.},
  title   = {Exact post-selection inference, with application to the lasso},
  journal = {The Annals of Statistics},
  volume  = {44},
  number  = {3},
  pages   = {907--927},
  year    = {2016},
  doi     = {10.1214/15-AOS1371}
}

@misc{FDA2023BriefingDocument,
  author       = {{U.S. Food and Drug Administration}},
  title        = {{FDA Briefing Document. Oncologic Drugs Advisory Committee Meeting, April 28, 2023. NDA 208558/Supplement 25, olaparib (Lynparza)}},
  howpublished = {Division of Oncology 1, Office of Oncologic Diseases},
  year         = {2023}
}

@article{Rothmann2012,
  author  = {Rothmann, Mark D. and Zhang, Jenny J. and Lu, Laura and Fleming, Thomas R.},
  title   = {Testing in a prespecified subgroup and the intent-to-treat population},
  journal = {Drug Information Journal},
  volume  = {46},
  number  = {2},
  pages   = {175--179},
  year    = {2012},
  doi     = {10.1177/0092861512436579}
}

@article{AloshHuque2013,
  author  = {Alosh, Mohamed and Huque, Mohammad F.},
  title   = {Multiplicity considerations for subgroup analysis subject to consistency constraint},
  journal = {Biometrical Journal},
  volume  = {55},
  pages   = {444--462},
  year    = {2013},
  doi     = {10.1002/bimj.201200065}
}

@article{GrafPoschKoenig2015,
  author  = {Graf, Alexandra C. and Posch, Martin and Koenig, Franz},
  title   = {Adaptive designs for subpopulation analysis optimizing utility functions},
  journal = {Biometrical Journal},
  volume  = {57},
  number  = {1},
  pages   = {76--89},
  year    = {2015},
  doi     = {10.1002/bimj.201300257}
}

@article{Ondra2016,
  author  = {Ondra, Thomas and Dmitrienko, Alex and Friede, Tim and Graf, Alexandra and Miller, Frank and Stallard, Nigel and Posch, Martin},
  title   = {Methods for identification and confirmation of targeted subgroups in clinical trials: a systematic review},
  journal = {Journal of Biopharmaceutical Statistics},
  volume  = {26},
  number  = {1},
  pages   = {99--119},
  year    = {2016},
  doi     = {10.1080/10543406.2015.1092034}
}

@article{KimaniToddStallard2015,
  author  = {Kimani, Peter K. and Todd, Susan and Stallard, Nigel},
  title   = {Estimation after subpopulation selection in adaptive seamless trials},
  journal = {Statistics in Medicine},
  volume  = {34},
  number  = {18},
  pages   = {2581--2601},
  year    = {2015},
  doi     = {10.1002/sim.6506}
}

@article{StallardKimani2018,
  author  = {Stallard, Nigel and Kimani, Peter K.},
  title   = {Uniformly minimum variance conditionally unbiased estimation in multi-arm multi-stage clinical trials},
  journal = {Biometrika},
  volume  = {105},
  number  = {2},
  pages   = {495--501},
  year    = {2018},
  doi     = {10.1093/biomet/asy004}
}

@misc{FithianSunTaylor2014,
  author        = {Fithian, William and Sun, Dennis and Taylor, Jonathan},
  title         = {Optimal inference after model selection},
  howpublished  = {arXiv:1410.2597},
  year          = {2014}
}

@misc{EMA2019Subgroups,
  author       = {{European Medicines Agency}},
  title        = {{Guideline on the investigation of subgroups in confirmatory clinical trials (EMA/CHMP/539146/2013)}},
  howpublished = {Committee for Medicinal Products for Human Use},
  year         = {2019}
}

@article{MarcusPeritzGabriel1976,
  author  = {Marcus, Ruth and Peritz, Eric and Gabriel, K. R.},
  title   = {On closed testing procedures with special reference to ordered analysis of variance},
  journal = {Biometrika},
  volume  = {63},
  number  = {3},
  pages   = {655--660},
  year    = {1976},
  doi     = {10.1093/biomet/63.3.655}
}

@article{Simes1986,
  author  = {Simes, R. J.},
  title   = {An improved {B}onferroni procedure for multiple tests of significance},
  journal = {Biometrika},
  volume  = {73},
  number  = {3},
  pages   = {751--754},
  year    = {1986},
  doi     = {10.1093/biomet/73.3.751}
}

@article{Bretz2011,
  author  = {Bretz, Frank and Posch, Martin and Glimm, Ekkehard and Klinglmueller, Florian and
             Maurer, Willi and Rohmeyer, Kornelius},
  title   = {Graphical approaches for multiple comparison procedures using weighted {B}onferroni,
             {S}imes, or parametric tests},
  journal = {Biometrical Journal},
  volume  = {53},
  number  = {6},
  pages   = {894--913},
  year    = {2011},
  doi     = {10.1002/bimj.201000239}
}

@article{Clarke2022,
  author  = {Clarke, Noel W. and Armstrong, Andrew J. and Thiery-Vuillemin, Antoine and Oya, Mototsugu and Shore, Neal and Loredo, Eugenia and others},
  title   = {Abiraterone and olaparib for metastatic castration-resistant prostate cancer},
  journal = {NEJM Evidence},
  volume  = {1},
  number  = {9},
  pages   = {EVIDoa2200043},
  year    = {2022},
  doi     = {10.1056/EVIDoa2200043}
}

@article{Saad2023,
  author  = {Saad, Fred and Clarke, Noel W. and Oya, Mototsugu and Shore, Neal and Procopio, Giuseppe and Guedes, Jo{\~a}o Daniel and others},
  title   = {Olaparib plus abiraterone versus placebo plus abiraterone in metastatic castration-resistant
             prostate cancer ({PROpel}): final prespecified overall survival results of a randomised,
             double-blind, phase 3 trial},
  journal = {The Lancet Oncology},
  volume  = {24},
  number  = {10},
  pages   = {1094--1108},
  year    = {2023},
  doi     = {10.1016/S1470-2045(23)00382-0}
}
